# Deep-UV Medical, Chemical and Biological Sensing Using Integrated Photonic and Optoelectronic Chips

Richard Soref

Engineering Department, University of Massachusetts at Boston, Boston, MA 02125 USA

**Abstract:** Nearly every molecule absorbs strongly between 140 and 240 nm, so a chip that measures light in this band can serve as a reagent-free, near-universal chemical sensor. This paper proposes integrated photonic and optoelectronic chips built for that purpose: absorption photometers, absorption spectrometers, fluorescence photometers and fluorescence spectrometers. They combine deep-UV sources, waveguides, sample cells, detectors and electronic chiplets on one sapphire or fluoride substrate. We describe six chip architectures and eleven applications in medical, chemical and biological sensing, with gas, liquid and solid samples. Medical uses include breath analysis of acetone, isoprene, ammonia and nitric oxide, bedside drug verification and checks of reprocessed surgical instruments. Chemical uses include reagent-free nitrate sensing in water, a VUV micro-gas-chromatograph and process-gas purity monitoring. Biological uses include label-free protein quantification, far-UV circular dichroism and native-fluorescence detection of microbes on surfaces, in water and in air. Applications that use 200–240 nm can be built on today's AlN/AlGaN-on-sapphire technology. Those below 200 nm need fluoride waveguides, microplasma sources and sealed packages. We rank the applications by readiness and propose solutions to the main obstacles: water and oxygen absorption, short path lengths, stray light and sample photodamage.

## I. INTRODUCTION

The 140–240 nm band is where molecules show their strongest electronic absorptions, yet almost no portable sensor uses it. Above 240 nm, most UV sensing depends on conjugated or aromatic groups. Below 240 nm, saturated molecules, small inorganic ions, peptide bonds and simple gases all absorb. Wavelengths below 200 nm are rich in information on molecular electronic structure, but their very high absorptivity and the need for vacuum kept them out of solid and liquid analysis [1,2]. Two developments now make chip-scale sensors in this band practical. First, AlN and AlGaN on sapphire supply emitters, waveguides and solar-blind detectors from about 205 nm upward [3–6]. Second, fluoride waveguides, microplasma sources and sealed micro-cavities can extend the chip to 140 nm [7,8]. This paper asks, and then answers, what such chips should measure. Section II covers the sensing physics. Section III proposes six chip architectures. Sections IV–VI describe medical, chemical and biological applications, covering gas, liquid and solid samples. Section VII ranks them, Section VIII addresses practical obstacles, and Section IX concludes.

## II. SENSING PHYSICS IN THE 140–240 nm BAND

Three optical signals are useful in this band: direct absorption, evanescent (ATR) sensing and native fluorescence. Each sample phase sets its own path-length limit. Fig. 1 combines a multi-wavelength absorption photometer with a fluorescence photometer; it has no grating or detector array, so it is not a spectrometer. For absorption, three AlGaN LEDs at different wavelengths between 210 and 240 nm feed waveguides that merge into one AlN guide. This guide crosses the sealed micro-cell and ends at an AlGaN photodiode that measures the transmitted light. Because all three wavelengths reach one detector, the LEDs are pulsed in turn, giving three absorbance readings: typically two within the analyte's absorption band and one outside it as a reference. For fluorescence, the same deep-UV light excites the sample, and a detector beside the cell collects the 300–360 nm emission at right angles to the excitation beam.

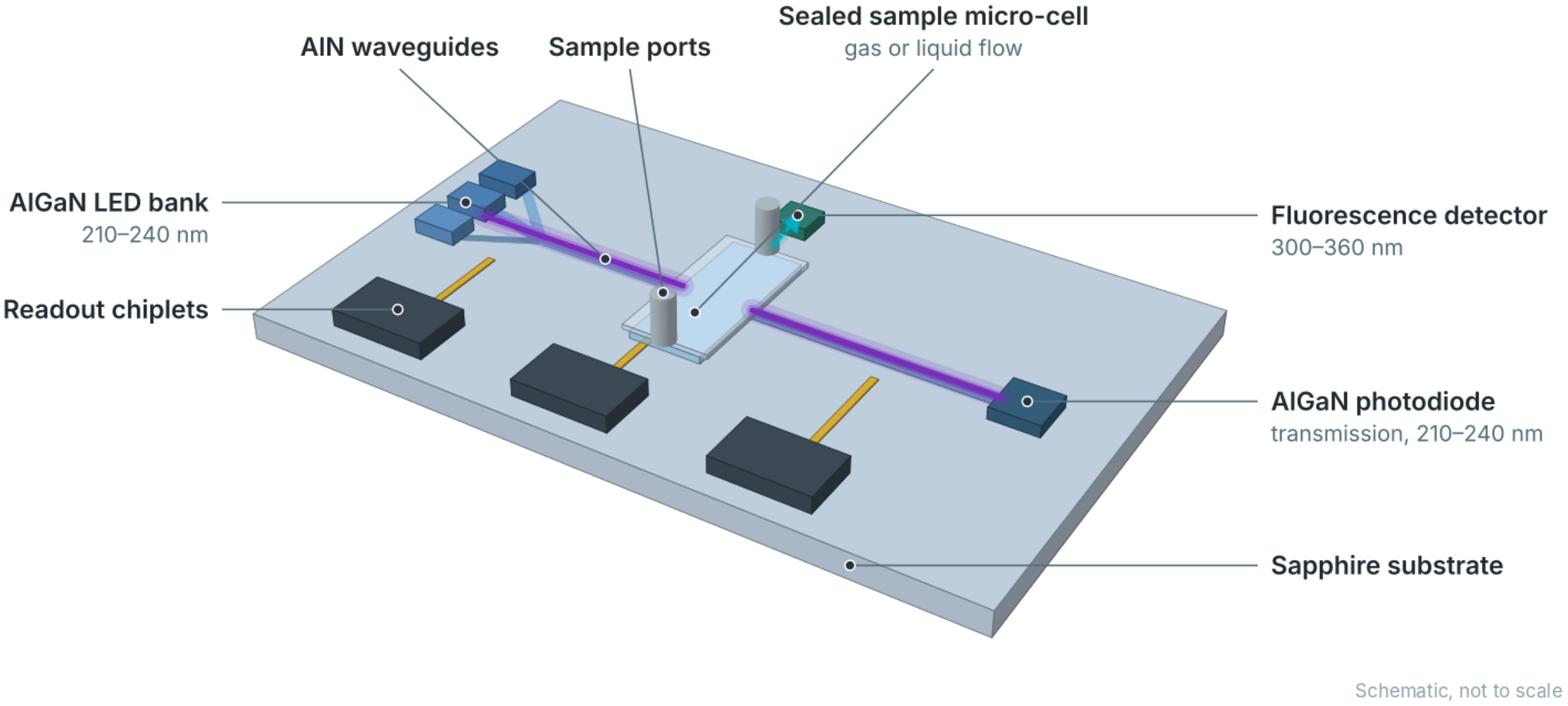

*Fig. 1. A deep-UV absorption and fluorescence photometer on sapphire: three time-multiplexed AlGaN LEDs, merging AlN waveguides, a sealed sample micro-cell, an AlGaN transmission photodiode, a side-mounted fluorescence detector and bonded readout chiplets.*

### A. Direct absorption

Absorbance follows the Beer–Lambert law, where $\varepsilon$ is the molar absorptivity, $c$ the concentration and $L$ the path length:

$$A = \log_{10}\left(\frac{I_0}{I}\right) = \varepsilon c L \tag{1}$$

Because $\varepsilon$ is large below 240 nm, short paths suffice for liquids and millimeter-to-meter paths for trace gases. Nitrate is a good example: it has a strong absorption peak near 210 nm and a much weaker one near 300 nm [9].

## B. Evanescent-wave (ATR) sensing

Water limits liquid paths. Liquid water absorbs about $10^5$ $cm^{-1}$ at 150 nm, which is why attenuated total reflection was developed for far-UV measurements of aqueous solutions [10]. In ATR, light reflects inside a higher-index material and its evanescent field samples only a thin layer of the liquid [11]. The penetration depth is:

$$d_p = \frac{\lambda}{2\pi\sqrt{n_1^2 \sin^2\theta - n_2^2}} \tag{2}$$

Here, $\lambda$ is the vacuum wavelength, $n_1$ and $n_2$ are the refractive indices of the internal-reflection material and the sample, respectively, and $\theta$ is the incidence angle measured from the interface normal. This expression assumes total internal reflection and defines the depth at which the evanescent-field amplitude falls to 1/e of its interface value.

At 160–200 nm, the penetration depth is tens of nanometers, so the path is short enough for water while the signal stays strong. A waveguide is a natural ATR element: its guided mode carries an evanescent tail into the sample along its whole length (Fig. 2). ATR far-UV spectroscopy measures water's first electronic transition near 160 nm without saturation [1,2].

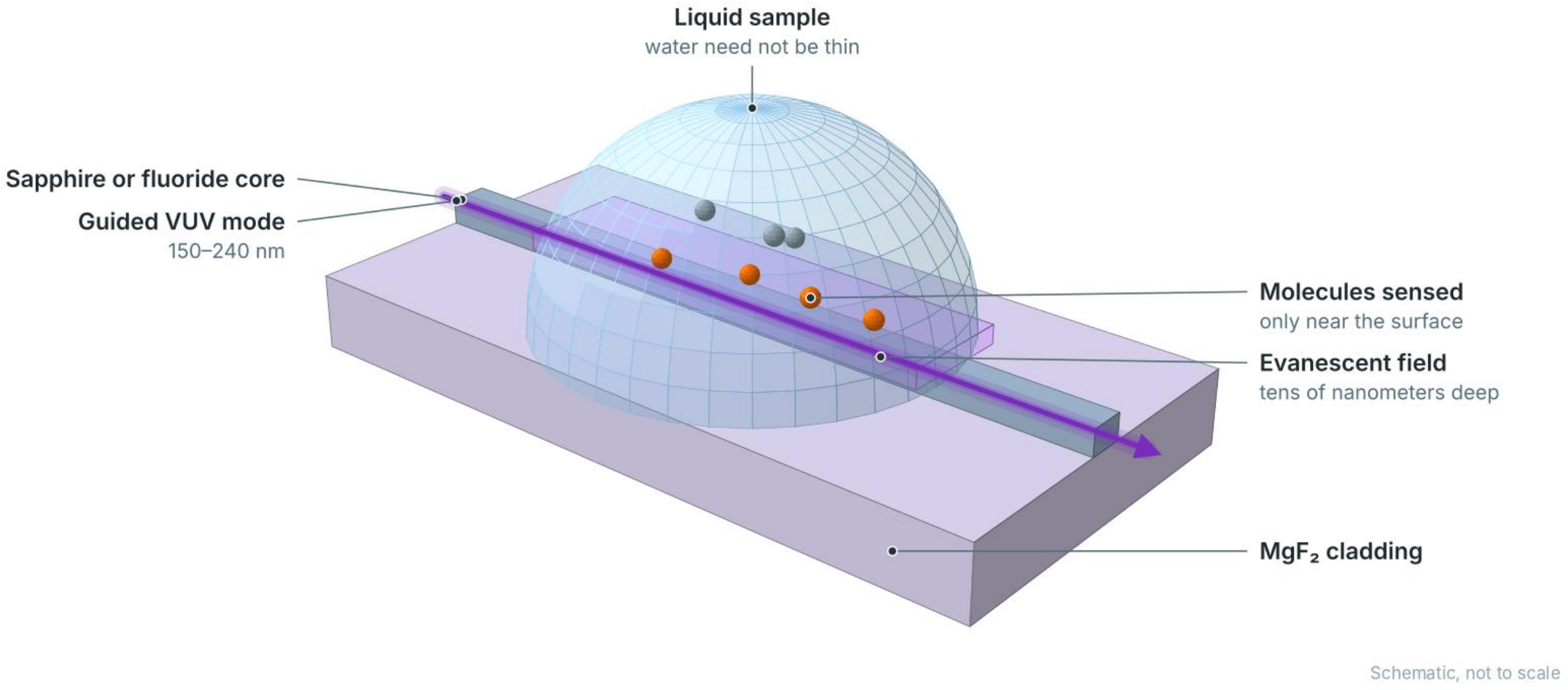

*Fig. 2. Evanescent sensing on a deep-UV waveguide: the guided mode's tail samples a thin layer of liquid above the core.*

## C. Native fluorescence

Tryptophan, tyrosine and other cell components fluoresce when excited at 220–240 nm, emitting near 300–360 nm [12]. Excitation below 250 nm detects microbes in their native state on natural materials while reducing background autofluorescence from some substrates, with no dyes or tags [13]. The emission lies outside 140–240 nm, so fluorescence chips need a second, longer-wavelength detector. Tables I and II list the key cellular fluorophores and the microbe groups that a fluorescence chip can detect, with an estimate of how easily each can be sensed [14,15].

TABLE I. KEY CELLULAR MOLECULES DETECTABLE BY THE FLUORESCENCE PHOTOMETER CHIP

| Molecule | Where it occurs | Best excitation (nm) | Emission peak (nm) | What it indicates | Works with 220–240 nm excitation? |
|---|---|---|---|---|---|
| Tryptophan (in proteins) | All cells, viruses and proteins | ~220, ~280 | ~330–350 | Total biomass or protein; the main signal that living material is present | Yes; strongest signal |
| Tyrosine (in proteins) | All cells and proteins | ~225, ~275 | ~303 | Second protein signal; its ratio to tryptophan differs between species | Yes |
| Phenylalanine | All proteins | ~210, ~257 | ~282 | Protein content; very weak emission | Weakly; hard to separate from tyrosine |
| NAD(P)H | Living, metabolizing cells | ~340 (also deep UV) | ~450–460 | Metabolic activity; live versus dead cells | Yes; weaker than tryptophan |
| Flavins (riboflavin, FAD, FMN) | Living cells, especially bacteria and fungi | ~450 (also ~265, ~370) | ~520–530 | Viability and redox state | Yes; weak |

Excitation and emission values are approximate peak positions.

TABLE II. MICROBES IN THEIR NATIVE STATE DETECTABLE BY THE FLUORESCENCE PHOTOMETER CHIP

| Microbe group (examples) | Typical samples | Main native signals | Detectability with the chip | Why it matters |
|---|---|---|---|---|
| Gram-negative bacteria (*E. coli*, *Pseudomonas aeruginosa*, *Klebsiella*, *Legionella*) | Water, hospital surfaces, food | Tryptophan, tyrosine, NADH, flavins; pyoverdine in *P. aeruginosa* | Good | Water safety, hospital infections, food contamination |
| Gram-positive bacteria (*Staphylococcus aureus* including MRSA, *Enterococcus*, *Listeria*) | Surfaces, instruments, food plants | Tryptophan, tyrosine, flavins | Good | Surgical-site infections, food recalls |
| Fungi and mold spores (*Aspergillus*, *Candida*, *Penicillium*) | Air, buildings, hospital wards | Tryptophan, NAD(P)H, flavins | Good | Infections in immunocompromised patients; building mold |
| Cyanobacteria and algae (*Microcystis*) | Lakes and reservoirs | Tryptophan; chlorophyll (~680 nm) and phycocyanin (~650 nm) | Good with an added red detector | Toxic blooms in drinking-water sources |

Native fluorescence identifies microbial classes, not species; species-level identification needs the fluorescence spectrometer of Section III-D and pattern recognition. Tryptophan persists in dead cells, whereas NAD(P)H and flavins come mainly from living cells, so the ratio of the two emission channels gives a rough viability estimate.

## D. Modes and Limits for the Three Sample Phases

Table III summarizes which sensing mode suits each sample phase and the limits that apply.

TABLE III. SENSING MODES AND THEIR LIMITS FOR GAS, LIQUID AND SOLID SAMPLES IN THE 140–240 NM BAND

| Sample | Absorption | Evanescent (ATR) | Fluorescence |
| --- | --- | --- | --- |
| **Gas** | Main mode. Needs 1 cm to several meters of path; $O_2$ and $H_2O$ interfere below about 195 nm. | Not useful; too few molecules sit in the thin evanescent layer. | Useful for airborne particles (bioaerosols) and a few gases such as $SO_2$. |
| **Liquid** | Micrometer to millimeter channels; water limits use below about 190 nm. | Best choice below 190 nm; senses only the first tens of nanometers. | Works well at 220–240 nm, where water barely absorbs; very concentrated samples can absorb their own excitation light. |
| **Solid** | Only for thin, transparent films. | Senses the top tens of nanometers by direct contact. | Main mode for surfaces such as instruments and food-plant surfaces; reads only the top surface layer. |

## III. CHIP ARCHITECTURES

Six architectures cover the applications in this paper; each shares the same substrate, emitter, detector and chiplet technology.

### A. Absorption photometer

The simplest chip measures one to four fixed wavelengths. In the two-wavelength example, an AlGaN LED at the analyte's absorption band feeds a waveguide splitter: one arm crosses the sample cell and the other bypasses it as a reference. Two AlGaN photodiodes measure both arms, and their ratio cancels drift in LED output. A second LED, at a wavelength outside the absorption band, shares the same waveguides. Pulsing the two LEDs in turn helps correct for turbidity and window fouling, provided their wavelength dependence is included in the calibration. This is the right format for nitrate, ozone or a single breath gas [16,17].

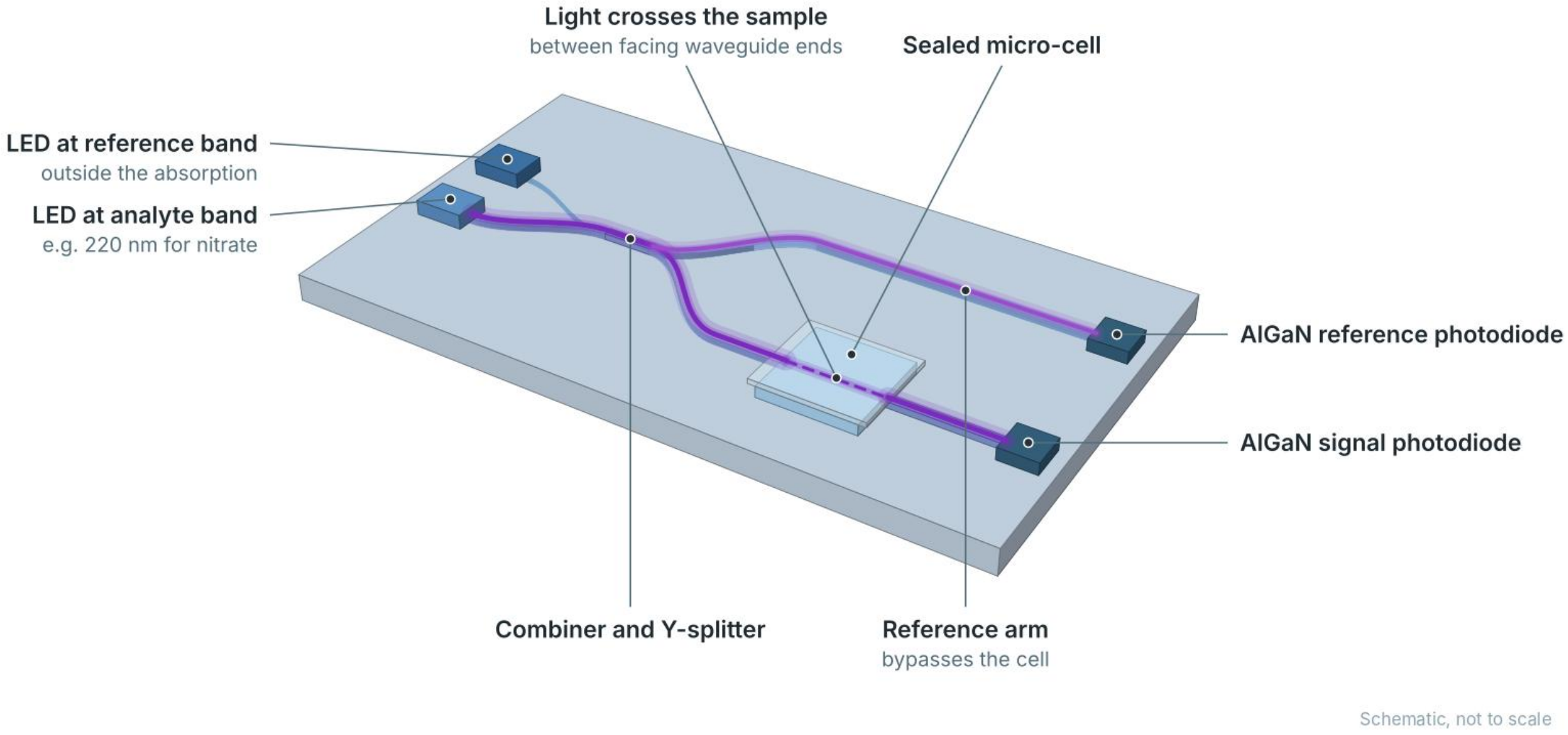

*Fig. 3. Dual-beam absorption photometer: AlGaN LEDs at an analyte and a reference wavelength, a waveguide combiner and Y-splitter, a sample arm whose light crosses a sealed*

*micro-cell between two facing waveguide ends, a reference arm that bypasses the cell, and two AlGaN photodiodes.*

## B. Absorption spectrometer

When several species overlap, a full spectrum is needed. Light from a broadband source, such as an $H_2/D_2$ microplasma giving a continuum from about 160 to 240 nm plus the 121.6 nm Lyman-α line, passes through the sample. A reflective concave grating then spreads the light onto a 64–256 pixel AlGaN detector array. Least-squares fitting to reference spectra separates the species [18].

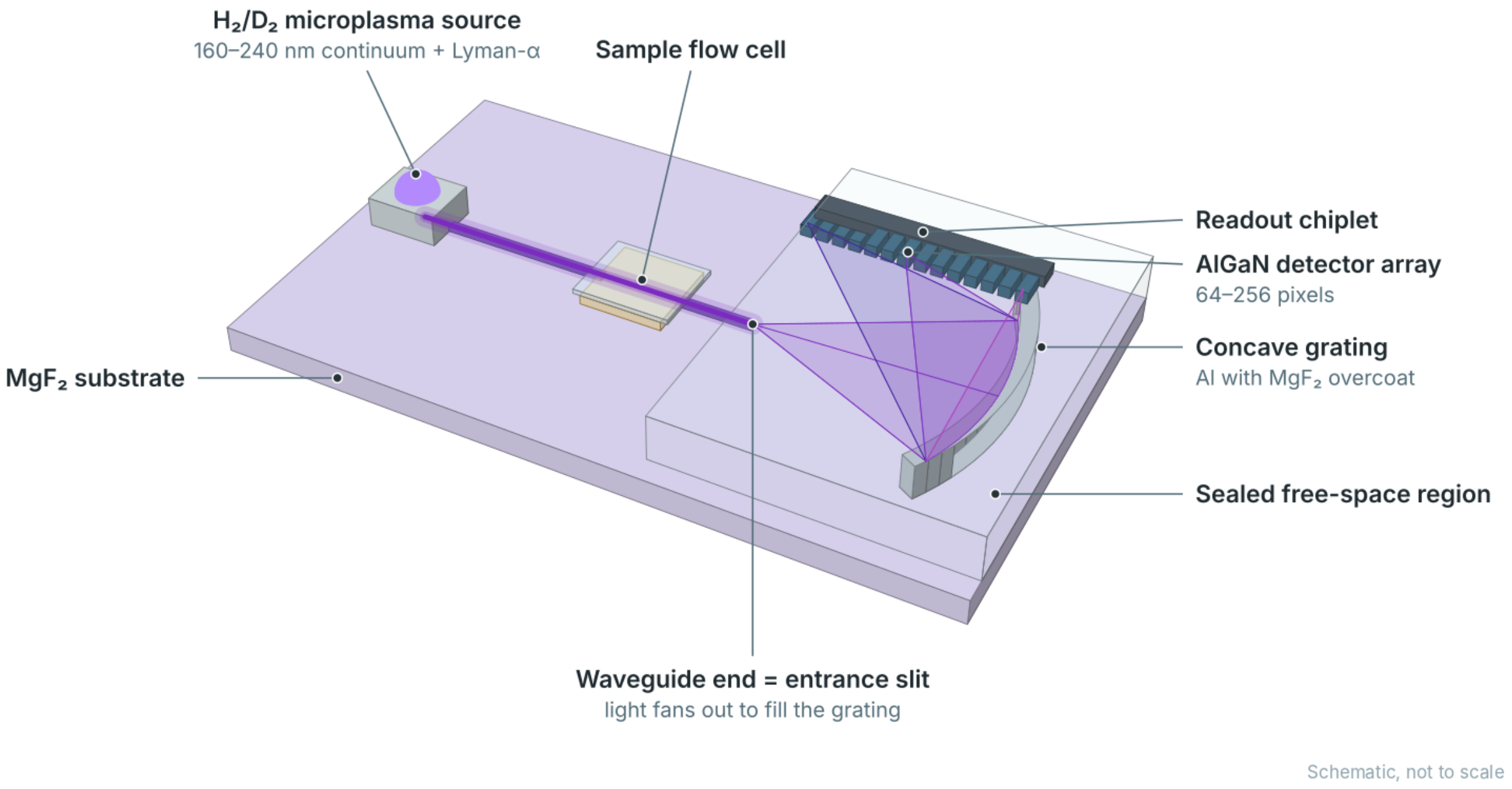

*Fig. 4. On-chip absorption spectrometer: an $H_2/D_2$ microplasma source (160–240 nm continuum plus Lyman-α) and a sample flow cell; the waveguide end acts as the entrance slit of a sealed free-space region, where the light fans out to an $Al/MgF_2$ concave grating that focuses each wavelength onto an AlGaN detector array with a readout chiplet.*

## C. Fluorescence photometer

A 220–230 nm LED or laser excites the sample at right angles to the collection path, which keeps scattered excitation light out of the detector. A thin-film filter passes 300–360 nm tryptophan emission to a GaN or silicon photodiode [12,15]. A second detector covering 400–500 nm can monitor longer-wavelength fluorescence associated with NADH and flavins; separating their contributions requires additional spectral channels or spectral fitting.

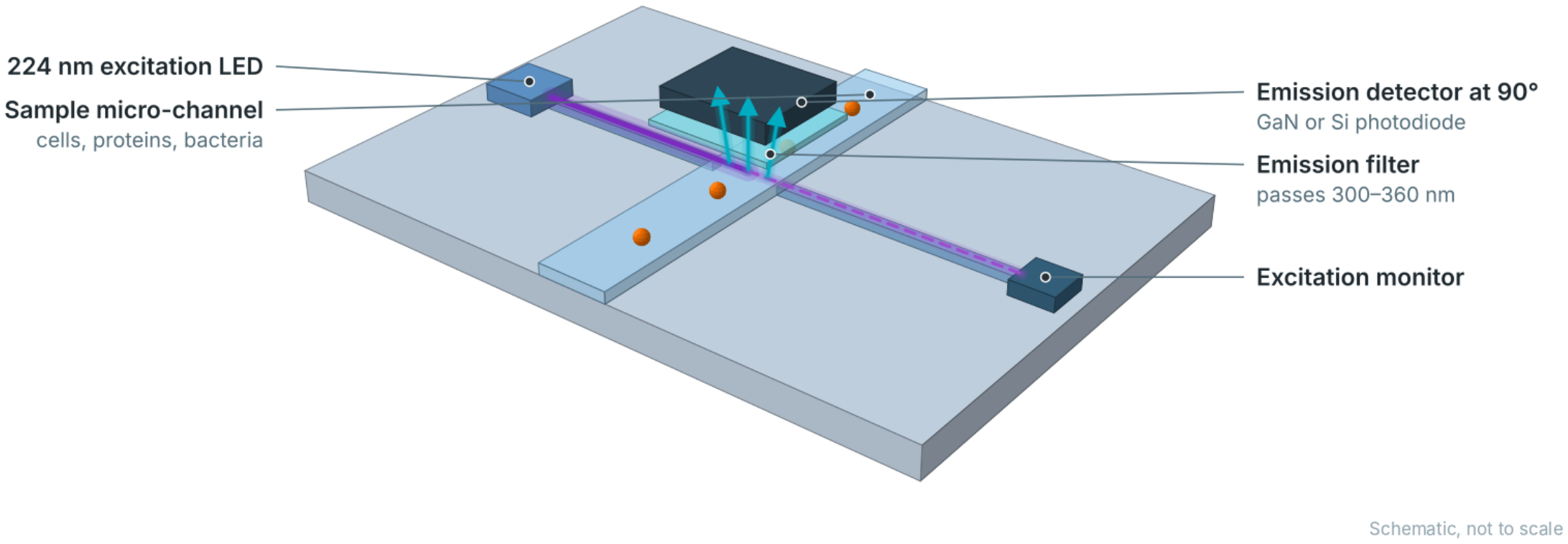

*Fig. 5. Fluorescence photometer: 224 nm excitation across a micro-channel, an emission filter and a 340 nm detector placed at 90°.*

### D. Fluorescence spectrometer

Collecting the full emission spectrum, or an excitation–emission matrix with several excitation LEDs, gives fingerprints that distinguish bacteria, spores, pollen and proteins [13,14]. Emission is collected by a waveguide, dispersed by a grating and read by a detector array that covers 280–500 nm.

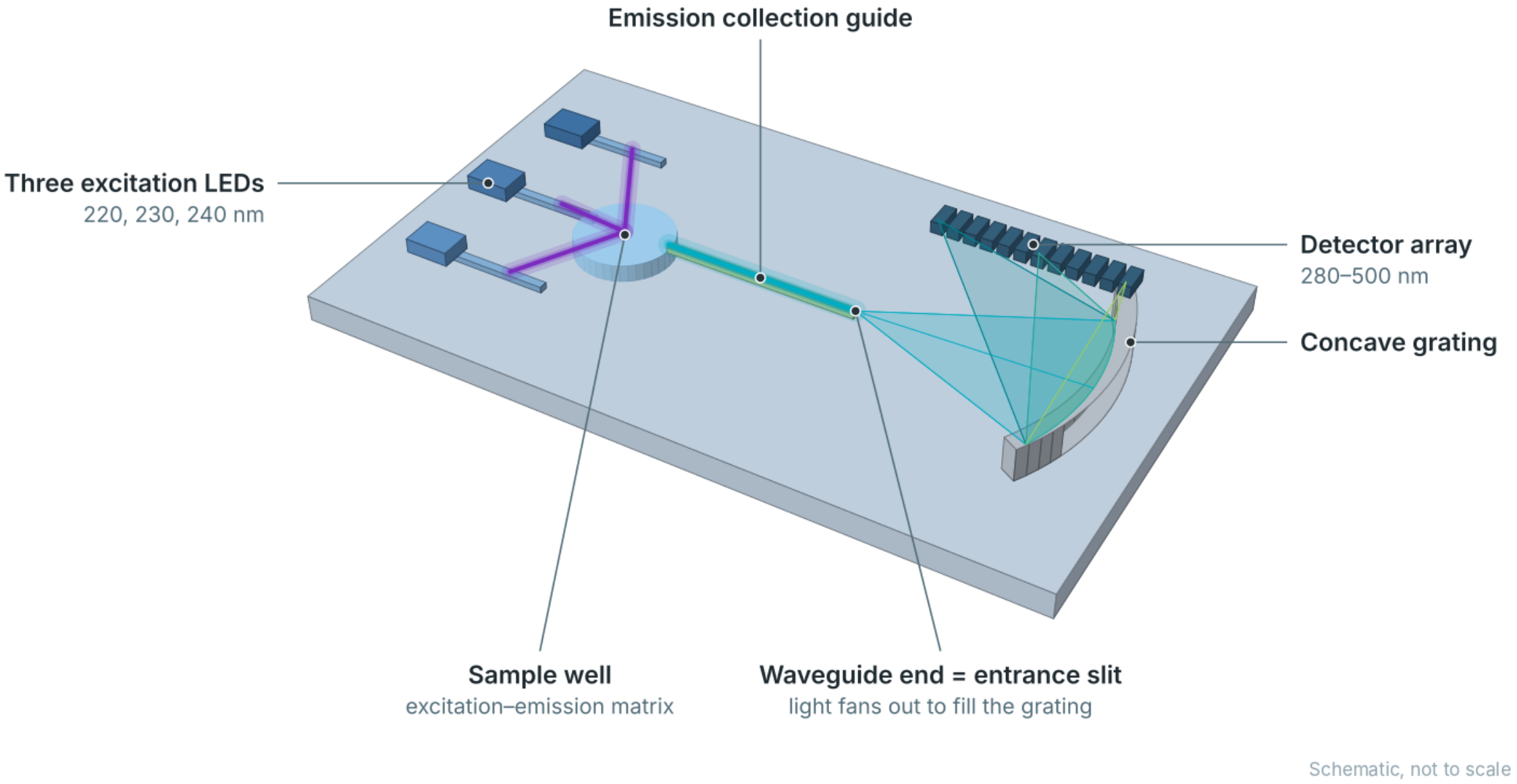

*Fig. 6. Fluorescence spectrometer: three excitation LEDs (220, 230 and 240 nm) excite a sample well; an emission-collection waveguide ends at an entrance slit, from which the 280–500 nm fluorescence fans out to a concave grating that focuses each wavelength onto its own pixel of a detector array.*

In Figs. 4 and 6, light leaves the end of a waveguide, crosses an open region and strikes a concave grating, which reflects each wavelength at a different angle onto its own pixel of the detector array. The waveguide end acts as the spectrometer's entrance slit, as in a classic Rowland-circle spectrometer: the light fans out to fill the curved grating, and the grating's curvature focuses each wavelength back to a point on its pixel. In Fig. 4 the light is the deep-UV beam that has passed through the sample (160–240 nm plus Lyman-$\alpha$), so the region between the waveguide end and the grating must be sealed and filled with nitrogen or held under vacuum, because oxygen in air absorbs strongly below about 200 nm. In Fig. 6 the light reaching the grating is not the deep-UV excitation but the sample's fluorescence at about 280–500 nm, which air transmits, so no sealing is needed; the light can cross open space or travel in a planar slab waveguide that confines it vertically, as in planar on-chip spectrometers.

## E. Hollow-core gas cell

Trace gases need long paths. A hollow-core double-spiral waveguide etched in sapphire and sealed with a lid gives 10–100 cm of path on a 1 $cm^2$ chip, with both ends at the chip edge [19–21]. Gas flows through inlet and outlet ports while light travels in the hollow core, guided by reflective or anti-resonant walls. A resonant cavity can further increase the effective path. The hollow core also removes material absorption below 200 nm.

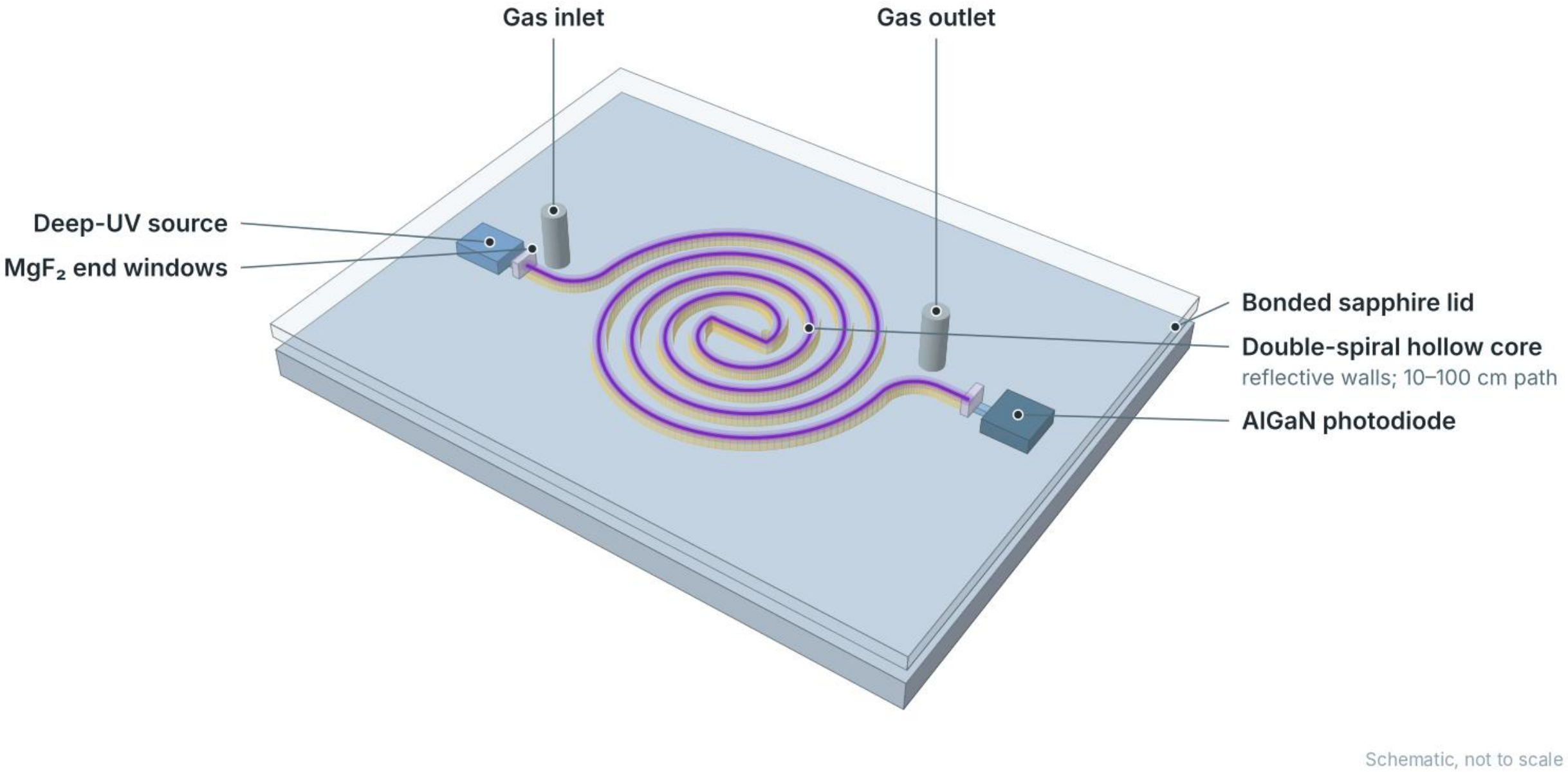

*Fig. 7. Hollow-core double-spiral gas cell: a sealed channel with reflective walls folds 10–100 cm of optical path onto the chip; both ends reach the chip edge, where $MgF_2$ windows couple a deep-UV source in and an AlGaN photodiode out, and gas enters and leaves through ports at each end.*

## F. Evanescent (ATR) liquid sensor

For water-rich samples below 190 nm, the sample flows over a long serpentine waveguide. Its evanescent field samples only the first tens of nanometers. A fluoride or sapphire core works to about 145 nm, which suits label-free protein measurements in water (Section VI-A) [2].

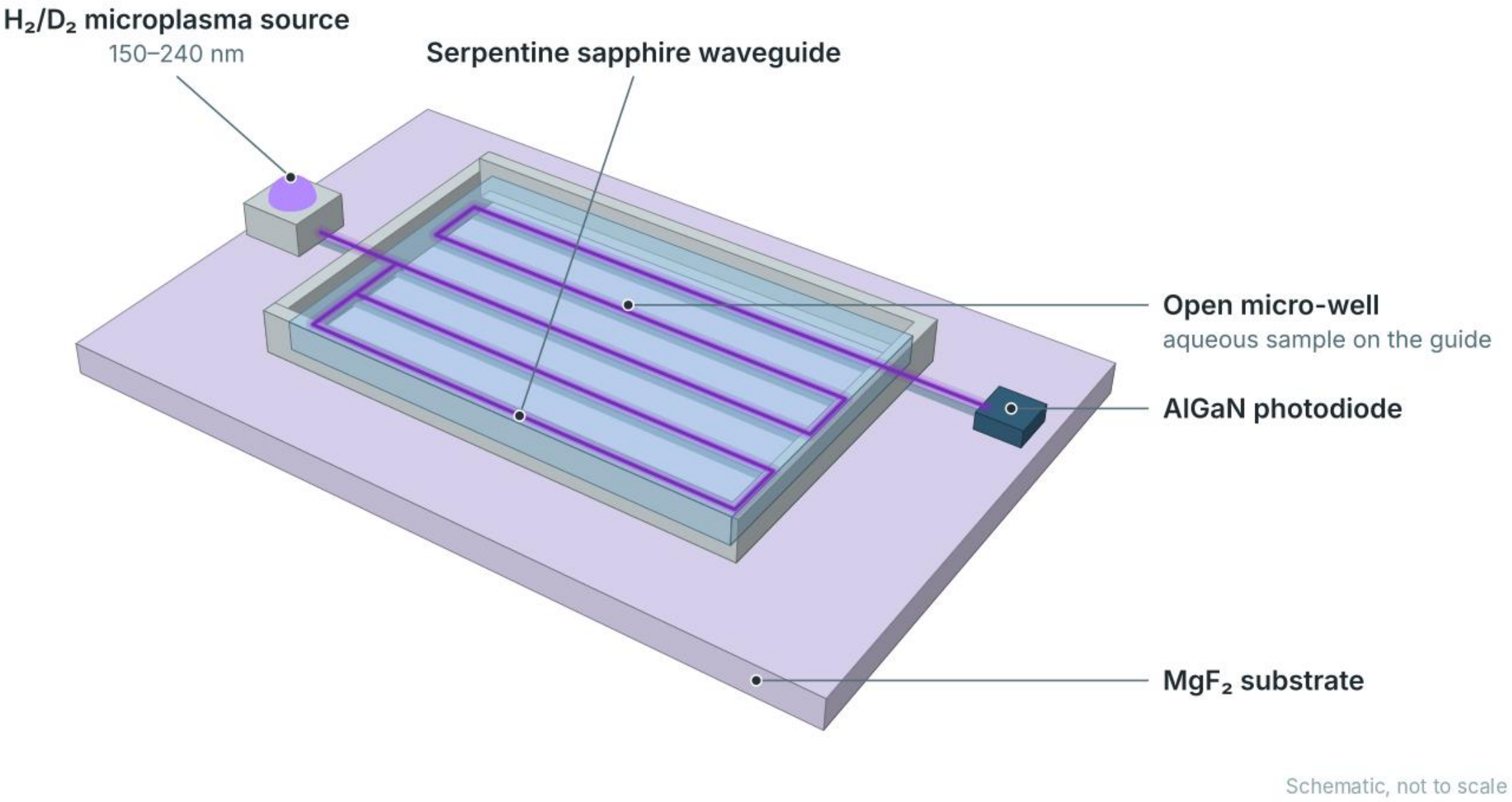

*Fig. 8. Evanescent liquid sensor: an $H_2/D_2$ microplasma source (150–240 nm) feeds a serpentine sapphire waveguide under an open micro-well, and an AlGaN photodiode measures the light remaining after evanescent absorption by the sample.*

# IV. MEDICAL APPLICATIONS

Four medical applications stand out: breath analysis of acetone and isoprene and of nitric oxide (gas samples), bedside drug verification (liquid) and instrument hygiene (solid surface).

## A. Breath analysis (gas)

Breath carries metabolic markers that absorb strongly below 240 nm, and UV sensing is less affected by water vapor than mid-infrared methods, so it needs no desiccant [21]. Acetone tracks ketosis and fat metabolism, and isoprene has been linked to cholesterol synthesis; a Tohoku team chose about 195 nm, where acetone absorbs more strongly, which also allowed simultaneous isoprene detection, and their UV hollow-fiber cell quantified breath isoprene with a detection limit below 100 ppb [21]. Ammonia, a marker of kidney and liver function, has a strong structured band below about 217 nm. The fractional concentration of exhaled nitric oxide (FeNO), a standard measure of airway inflammation in asthma [22], is the hardest target: a deep-UV system reached a 1 ppb detection limit at 225–230 nm but used a 10 m multipass cell [23], so a chip version needs a hollow-core spiral plus a resonant cavity.

The proposed breath chip (Fig. 9) is a three-wavelength absorption photometer built around a long-path hollow-core gas cell. Independent quantification of acetone, isoprene, ammonia and nitric oxide requires additional independent spectral measurements or a separation step, and the system must be calibrated for overlapping absorptions. Exhaled breath passes through a disposable mouthpiece and a heated inlet, which prevents condensation, and flows through a double-spiral channel etched in sapphire and sealed by a bonded lid. The spiral folds 10–100 cm of optical path onto about 1 $cm^2$ of chip, while its microliter volume lets a single breath flush it in under a second. Because the gas core has a lower refractive index than its walls, light is guided by reflection from mirror-coated ($Al/MgF_2$) or anti-resonant walls rather than by total internal reflection [19,20], and gentle bends keep the reflection loss low. The double spiral winds in and back out, so both ends reach the chip edge. The sources, an $H_2/D_2$ microplasma filtered to about 195 nm (acetone and isoprene) and 205 nm (ammonia) and an AlGaN LED at 226 nm (nitric oxide), are pulsed in turn and coupled through short sapphire waveguides and an $MgF_2$ window into one end of the spiral; an AlGaN photodiode at the other end measures the transmitted light. A measurement of room air before each breath provides a baseline, but correction for oxygen absorption near 195 nm must account for the difference in oxygen concentration between room air and exhaled breath.

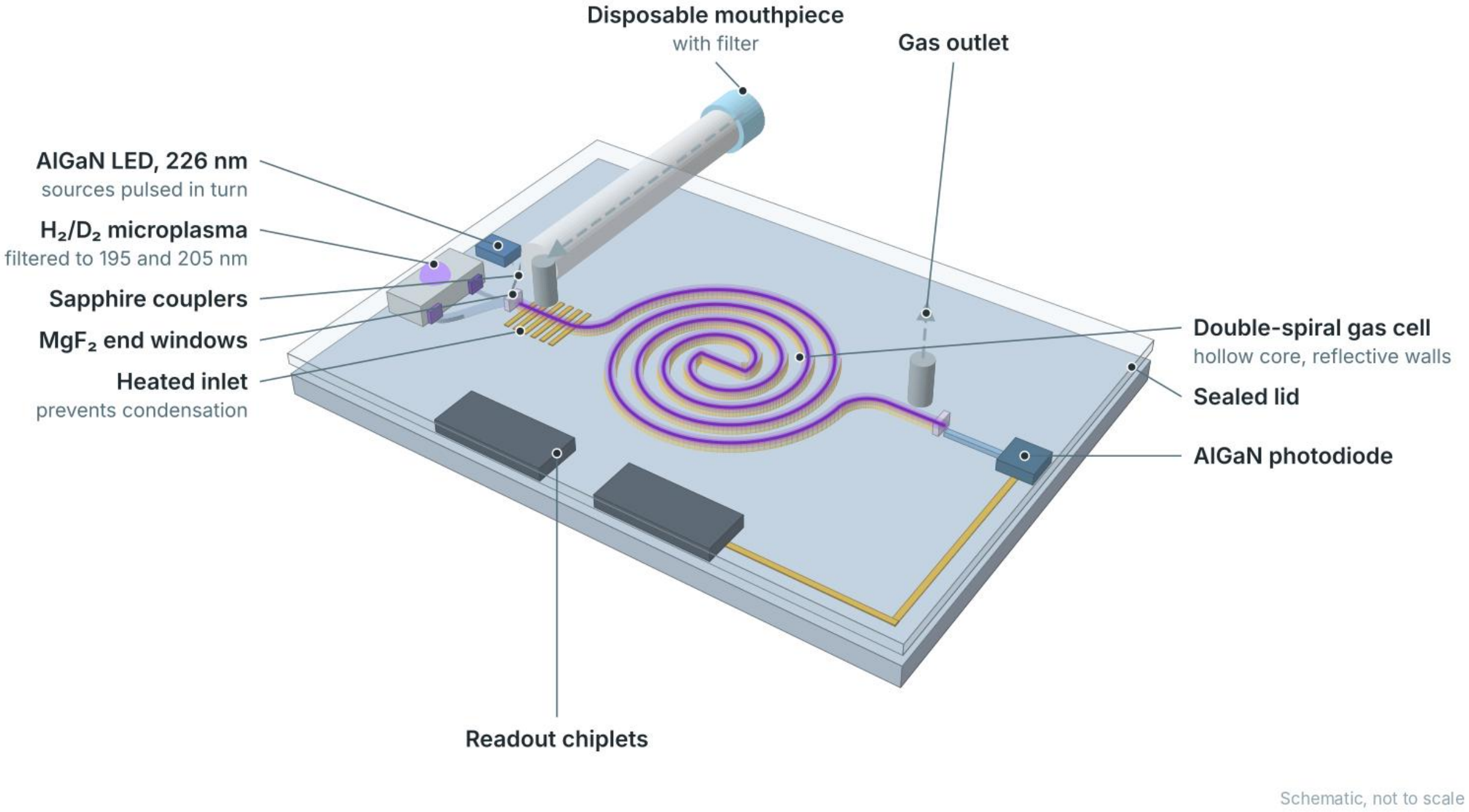

*Fig. 9. Breath-analysis chip: a three-wavelength absorption photometer with a disposable mouthpiece, heated inlet, double-spiral hollow-core gas cell, pulsed deep-UV sources (a filtered $H_2/D_2$ microplasma and an AlGaN LED), sapphire couplers, $MgF_2$ end windows and an AlGaN photodiode with readout chiplets.*

## B. Bedside drug verification (liquid)

Most drugs absorb at 200–240 nm, so a small absorption spectrometer can confirm both the identity and the concentration of a drug in an IV bag or syringe before it reaches the patient. This targets dose and drug-mix-up errors, especially in chemotherapy compounding and pediatric care. A disposable micro-cuvette snaps onto the chip and is filled from the syringe or line port (Fig. 10).

The source is a cluster of AlGaN micro-LEDs whose peak wavelengths are staggered across 210–240 nm, for example eight LEDs about 4 nm apart; their emission is merged into one AlN waveguide, giving a broad deep-UV band [3]. After passing through the drug sample in the disposable micro-cuvette, the light enters a 1×8 waveguide splitter that feeds eight AlGaN photodiodes, each behind a different narrowband filter, so each pixel reads one 4 nm slice of the band. Together the eight pixels record an eight-point absorbance spectrum in a single measurement, with no grating or moving parts. Comparing sample and blank readings gives the absorbance in each band. The result chiplet matches the spectral shape against a drug library to confirm identity, and uses the Beer–Lambert law at the strongest band to confirm concentration.

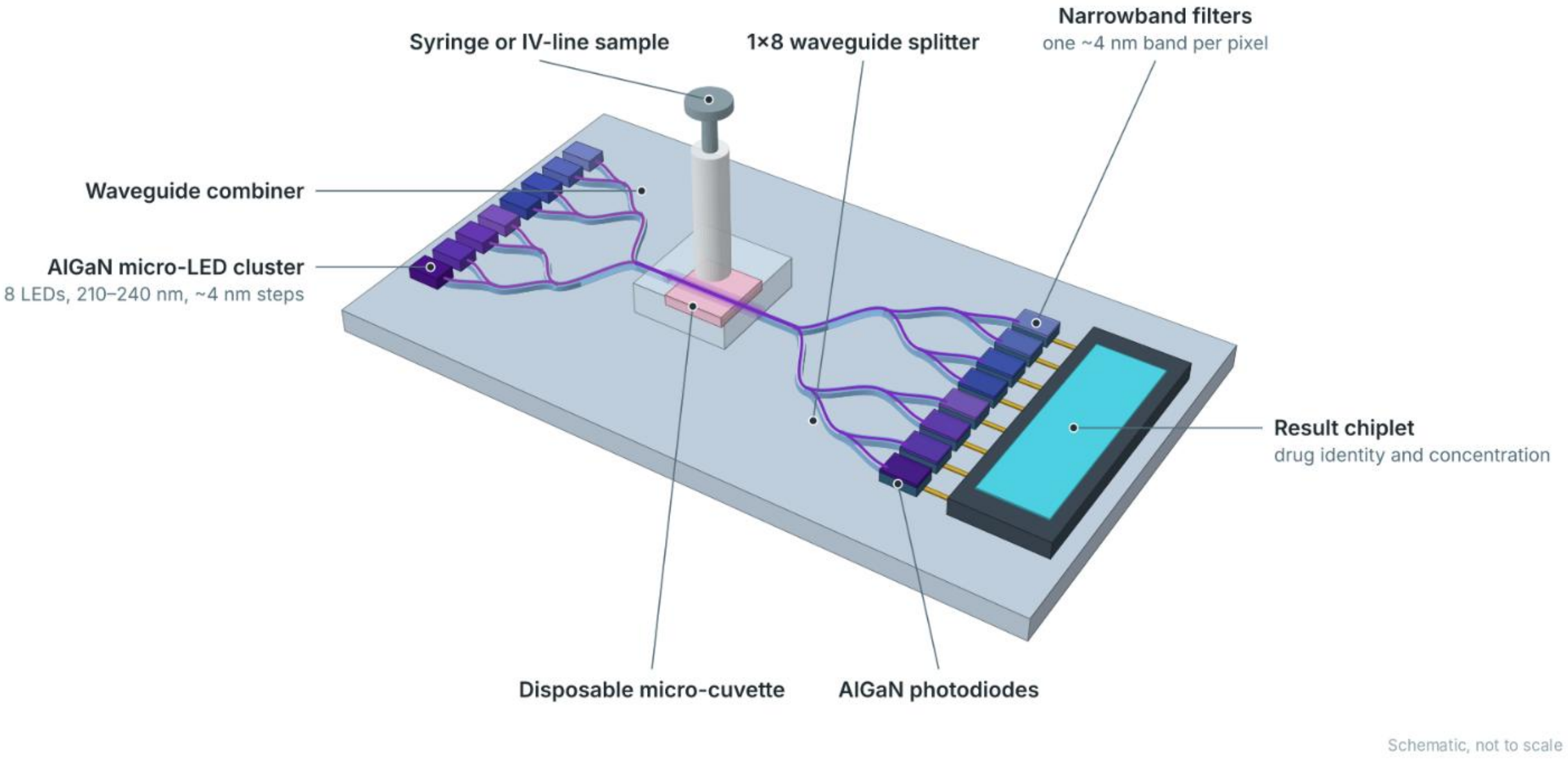

*Fig. 10. Drug-verification chip: eight AlGaN micro-LEDs spanning 210–240 nm feed, through a waveguide combiner, a disposable micro-cuvette filled from a syringe or IV line; a 1×8 waveguide splitter sends the transmitted light to eight filtered AlGaN photodiodes, and a result chiplet reports drug identity and concentration.*

### C. Checking reprocessed instruments (solid surface)

Residual protein can indicate inadequate cleaning, and viable pathogenic microorganisms remaining on surgical instruments and endoscopes can cause infections. A handheld native-fluorescence scanner could screen hospital surfaces and reusable medical devices for residual fluorescent biological material after cleaning [15]; fluorescence alone cannot confirm disinfection or sterility. The handheld scanner in Fig. 11 is a fluorescence photometer whose deep-UV chip forms the underside of the scanner body, so its sources and detectors look straight down at the instrument. AlGaN LEDs at 224 nm illuminate a small spot through the sapphire chip face, exciting tryptophan in any residual protein or bacteria. The 330–350 nm emission returns through the same face to GaN photodiodes behind a filter that blocks scattered 224 nm light, while a solar-blind AlGaN photodiode monitors the excitation level for normalization. A readout chiplet compares the emission with a clean-surface threshold and triggers an alarm when residue is detected.

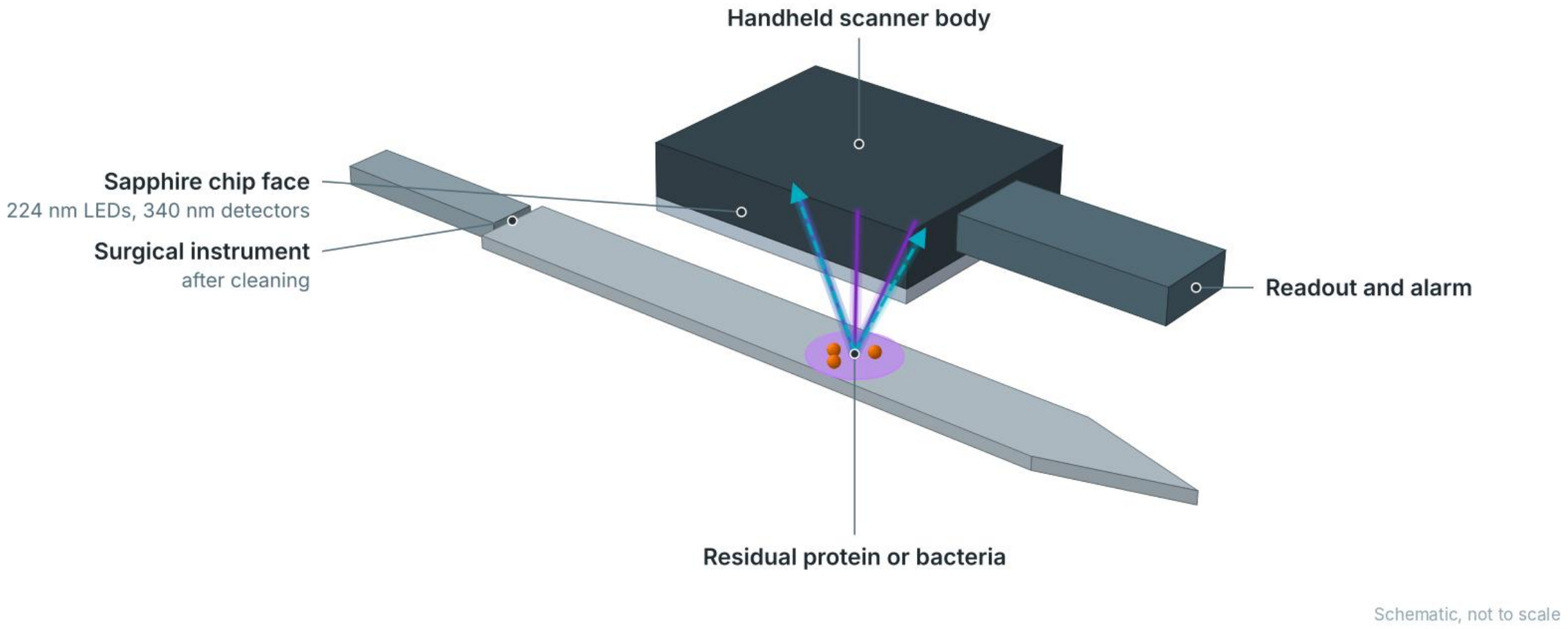

*Fig. 11. Handheld instrument-hygiene scanner: 224 nm excitation spot, 340 nm emission detectors and a readout chiplet over a surgical instrument.*

## V. CHEMICAL APPLICATIONS

Three chemical applications cover water, volatile organic compounds in air and industrial gases.

### A. Reagent-free nitrate sensing in water (liquid)

Nitrate is optically detectable at 217–240 nm with no chemical reagents [16], and in-situ UV sensors already work in rivers and oceans. An early low-power design resolved nitrate changes of about 0.21 µmol/L, using a 300 nm channel to correct for lamp drift and particle scattering [17]. A chip version would cut the cost of each sensor enough for dense networks: drinking-water plants, farm drainage, aquaculture tanks and household wells. Nitrite, bromide and dissolved organic carbon are measured in the same spectrum. Interference from bromide in seawater is handled by spectral fitting [16].

The nitrate chip in Fig. 12 is a four-wavelength absorption photometer built into a water line. Water flows through a channel etched in the sapphire chip and sealed with a bonded lid, so the channel walls themselves form UV-transparent windows. Four AlGaN LEDs sit on one side of the channel, at 220, 230 and 240 nm plus a 300 nm reference. Each feeds a short waveguide that ends at the channel wall. The light leaves the waveguide, crosses the flowing water straight through the full channel width, and enters a matching waveguide on the opposite wall that carries it to a photodiode. The channel width, a few millimeters, sets the optical path, chosen so that absorbance stays measurable across normal drinking-water nitrate levels. Nitrate absorbs strongly at 220 nm and progressively less at 230 and 240 nm, which lets the chip separate nitrate from nitrite and dissolved organic matter. Nitrate absorbs much more weakly near 300 nm than near its main deep-UV band, so the 300 nm channel can help estimate background attenuation. The correction must account for residual nitrate absorption, other absorbing species, and the wavelength dependence of scattering and fouling.

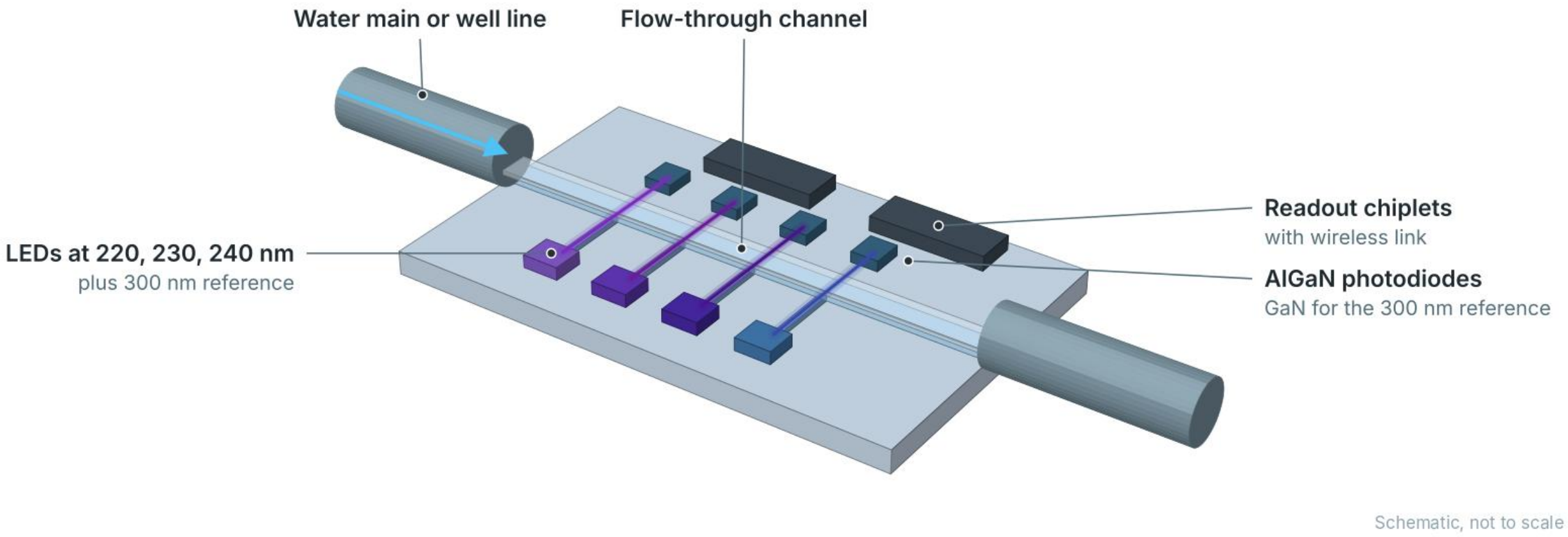

*Fig. 12. Nitrate sensing chip in a water pipe: a flow-through channel, AlGaN LEDs at 220, 230 and 240 nm plus a 300 nm reference, and AlGaN photodiodes (GaN for the reference) on the opposite channel wall, with readout chiplets.*

## B. VUV micro-gas-chromatograph (gas)

Gas chromatography separates mixtures but needs a detector. VUV absorption works as a near-universal one, since virtually all species have unique gas-phase absorption spectra between about 120 and 240 nm [18]. Pairing a MEMS GC column [24] with a VUV spectrometer chip gives a handheld analyzer for solvents, benzene and other volatile organic compounds, refinery streams and indoor air (Fig. 13).

The separated compounds leave the MEMS column one at a time and flow through a hollow-core cell on the sapphire chip, where a microplasma source sends deep-UV light along the cell. A hydrogen or deuterium microplasma gives a continuum from about 160 to 240 nm plus the 121.6 nm Lyman-α line. As each compound passes, it absorbs light at its own characteristic wavelengths. At the end of the cell, the light crosses a short sealed free-space region to an aluminum concave grating with an $MgF_2$ overcoat, which spreads the wavelengths and focuses them onto a linear array of high-aluminum AlGaN photodiodes; each pixel records a narrow wavelength interval within the illuminated 160–240 nm continuum; the 121.6 nm line can provide an additional isolated measurement if the optical train transmits it. The readout chiplet captures a full absorption spectrum several times per second. Each compound is identified by matching both its retention time and its VUV spectrum against a library, and its amount follows from the absorbance via the Beer–Lambert law.

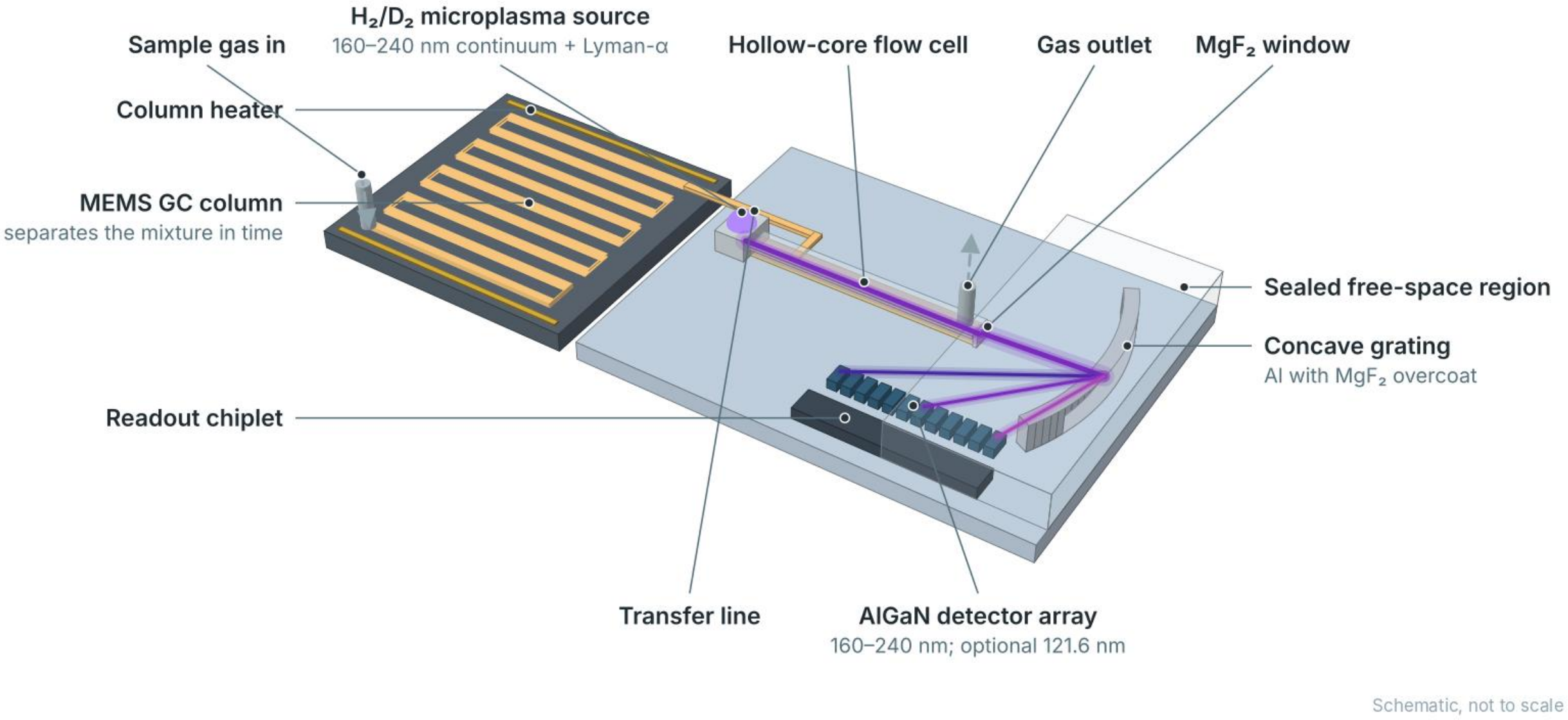

*Fig. 13. VUV micro-gas-chromatograph: a heated MEMS GC column separates the sample gas in time; a transfer line carries each compound into a hollow-core flow cell lit by an $H_2/D_2$ microplasma source; light leaving the cell through an $MgF_2$ window crosses a sealed free-space region to an $Al/MgF_2$ concave grating, which disperses it onto an AlGaN detector array read by a readout chiplet.*

### C. Process-gas purity (gas)

Semiconductor fabs need $N_2$, Ar and $H_2$ with ppb-level $H_2O$ and $O_2$. Both absorb strongly between 140 and 190 nm, so an inline VUV chip can read them directly, with fast response and no consumables. The same chip can check exhaust gases for $SO_2$, $NH_3$, $O_3$ and $H_2S$ at 190–240 nm.

## VI. BIOLOGICAL APPLICATIONS

Four biological applications use the strong absorption of peptide bonds and the native fluorescence of cells.

### A. Label-free protein and peptide quantification (liquid)

The peptide bond absorbs strongly at 190–214 nm, far more than the aromatic band at 280 nm used in most labs [25]. This makes the signal larger and less dependent on the protein's aromatic amino-acid content than absorbance at 280 nm. Uses include monitoring protein concentration in bioreactors and purification columns, detection in microfluidic separations, and peptide drug quality control. Nucleic acids also absorb strongly near 200 nm and can interfere with protein quantification; estimating protein/DNA ratios requires validated spectral separation or additional wavelength measurements. Micrometer-scale channels or evanescent sensing keep water absorption manageable.

## B. Far-UV circular dichroism on a chip (liquid)

Circular dichroism at 180–240 nm reveals a protein's secondary structure, its helix and sheet content, and changes in it signal unfolding or aggregation [26]. Today this needs a benchtop instrument or a synchrotron. A chip version alternates left- and right-circular polarization with a photoelastic modulator, a sapphire waveguide strained by AlN piezoelectric films [27], and reads the difference with lock-in detection (Fig. 14). It would let biologic-drug makers check every batch and formulation for structural changes.

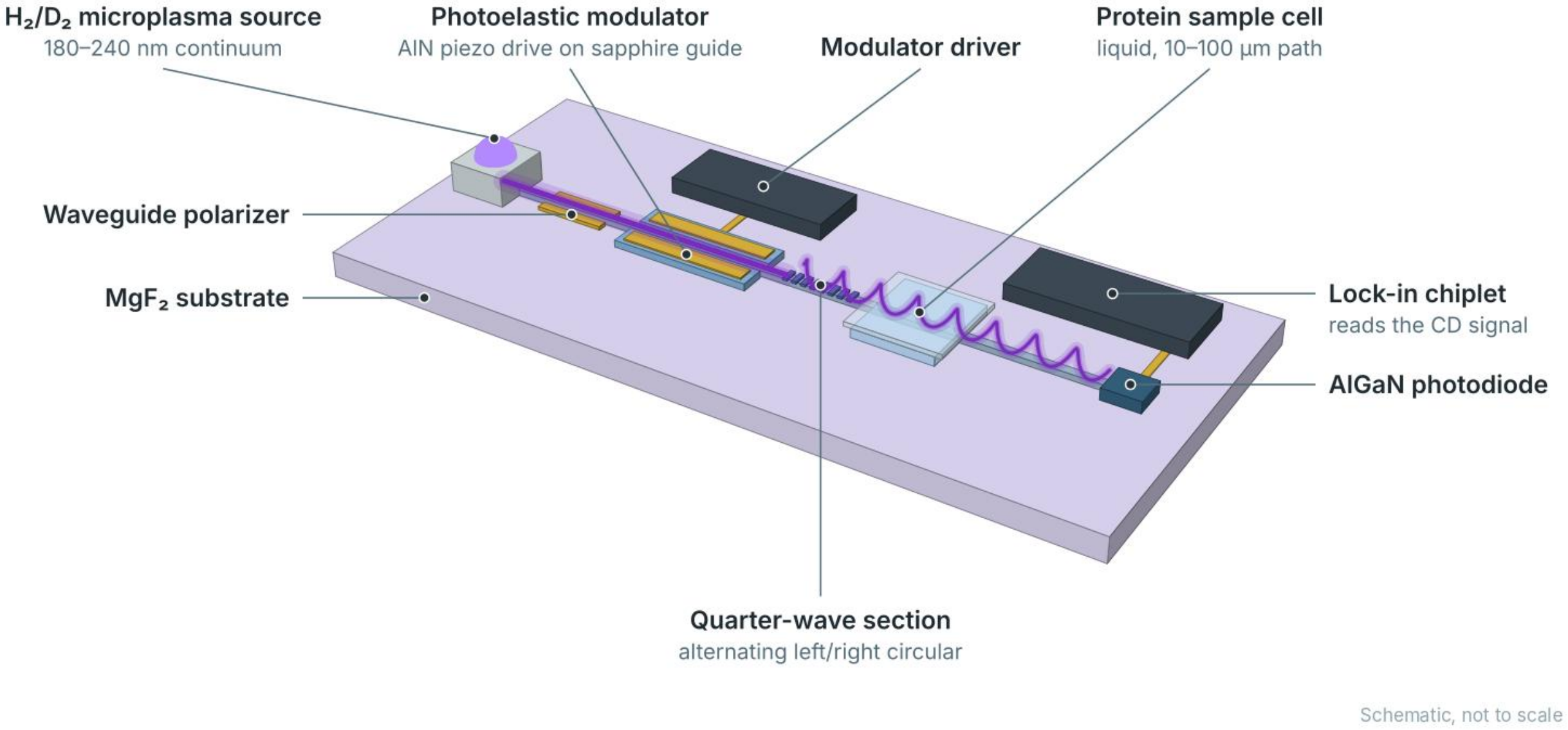

*Fig. 14. Far-UV circular-dichroism chip on $MgF_2$: an $H_2/D_2$ microplasma source (180–240 nm), a waveguide polarizer, a sapphire-guide photoelastic modulator [27] driven by AlN piezoelectric films, a quarter-wave section that produces alternating left- and right-circular light, a liquid protein sample cell, an AlGaN photodiode, and lock-in and driver chiplets.*

The protein sample in Fig. 14 is a liquid, typically 0.1–1 mg/mL of protein in a water-based buffer, held in a sealed micro-cell only a few microliters in volume. The circularly polarized light passes straight through the cell. Water and most buffer salts absorb strongly below about 200 nm, so the optical path is kept very short, about 10–100 µm, with the shortest paths used for the lowest wavelengths. For the same reason the solution must have sufficiently low absorbance over the measurement band, for example by using a suitably dilute phosphate buffer and, where compatible, fluoride rather than chloride salts, with chloride and other strongly absorbing additives avoided [26]. The cell windows may be sapphire or $CaF_2$, provided their transmission is adequate over the measurement band. Sapphire is birefringent, so its crystal orientation must be controlled; stress-induced birefringence must also be minimized in either material to preserve the intended polarization.

## C. Microbes on surfaces and in water (solid, liquid)

Native fluorescence detects bacteria without dyes [13]. In one study, bacteria excited at 224 nm fluoresced clearly while the siderite and basalt they sat on did not [28]. Chip fluorescence photometers could check food-processing surfaces, water-treatment outlets and hospital rooms in seconds, and a fluorescence spectrometer could classify what it finds.

### D. Bioaerosol monitoring (gas with particles)

Bioaerosol monitors detect airborne bacteria, spores and pollen by their native fluorescence, helping distinguish them from some nonbiological particles, although fluorescent interferents can cause false positives [14]; a low-cost chip version could protect hospital wards, clean rooms, transit systems and public buildings (Fig. 15).

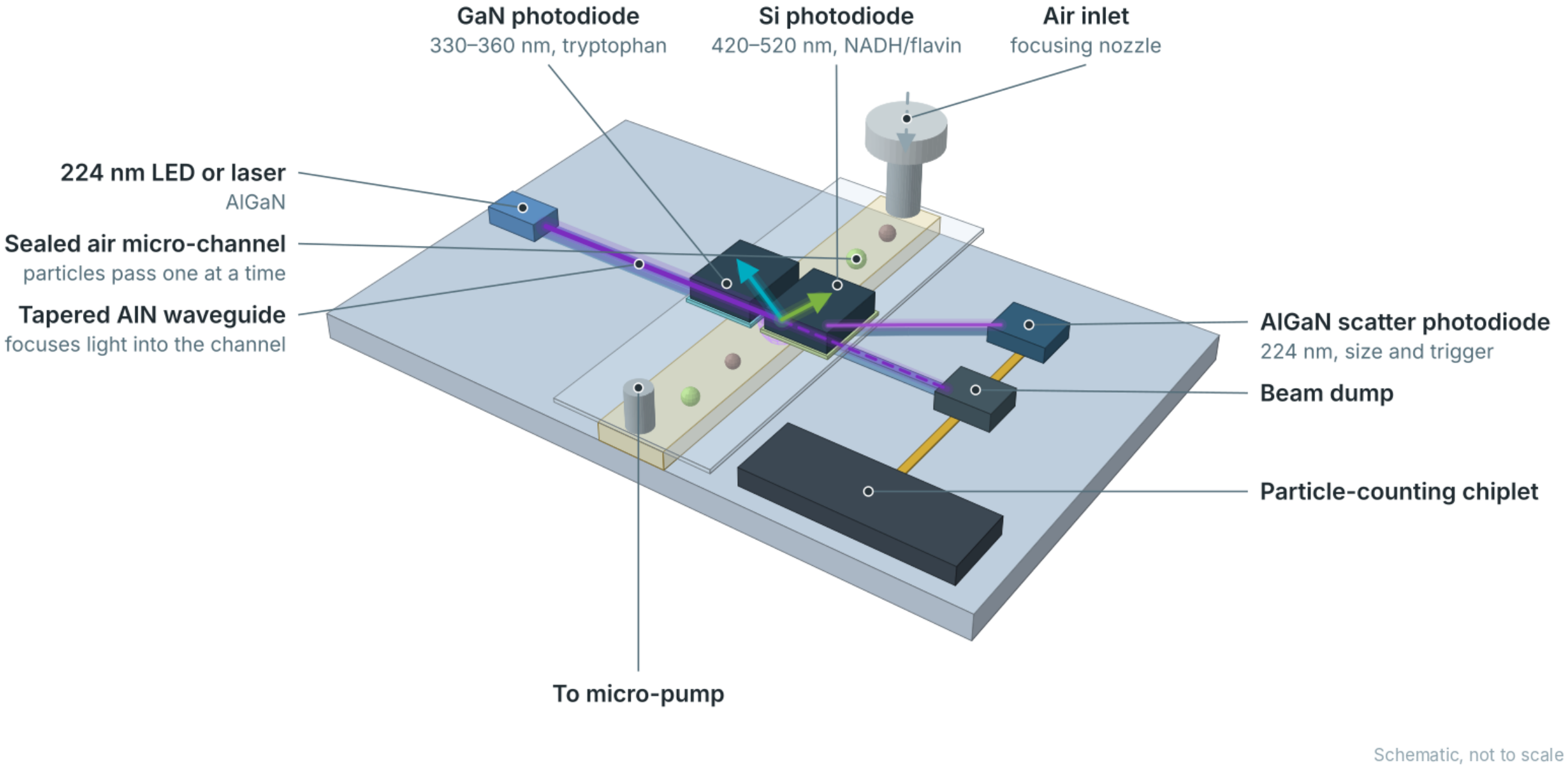

*Fig. 15. Bioaerosol fluorescence chip: a 224 nm AlGaN source and tapered AlN waveguide illuminate particles passing one at a time through a sealed air micro-channel; GaN (330–360 nm) and Si (420–520 nm) photodiodes record tryptophan and NADH/flavin fluorescence, an AlGaN photodiode records 224 nm side scatter, and a particle-counting chiplet classifies each particle.*

The bioaerosol chip (Fig. 15) keeps all of its light inside the chip. A 224 nm AlGaN LED or laser diode feeds a tapered AlN waveguide that narrows the light to a small spot at the wall of a sealed air micro-channel. A focusing nozzle draws air into the channel so that particles pass the spot one at a time; the light crosses only the channel width before entering a beam-dump waveguide on the far side. Each particle scatters some 224 nm light into an angled waveguide leading to a solar-blind AlGaN photodiode, which triggers the measurement and estimates particle size. Biological particles also fluoresce: a GaN photodiode above the spot, behind a 330–360 nm filter, records tryptophan emission, and a silicon photodiode behind a 420–520 nm filter records NADH and flavin emission. The particle-counting chiplet uses scatter and two-color fluorescence to classify particles probabilistically; distinguishing bacteria, spores and pollen from nonbiological particles requires validated classification data.

# VII. APPLICATIONS COMPARED AND PRIORITIZED

Six applications are proposed as initial development priorities. Most target measurements at 200–240 nm, but the proposed acetone/isoprene breath sensor operates near 195 nm and requires separate assessment of source and waveguide readiness.

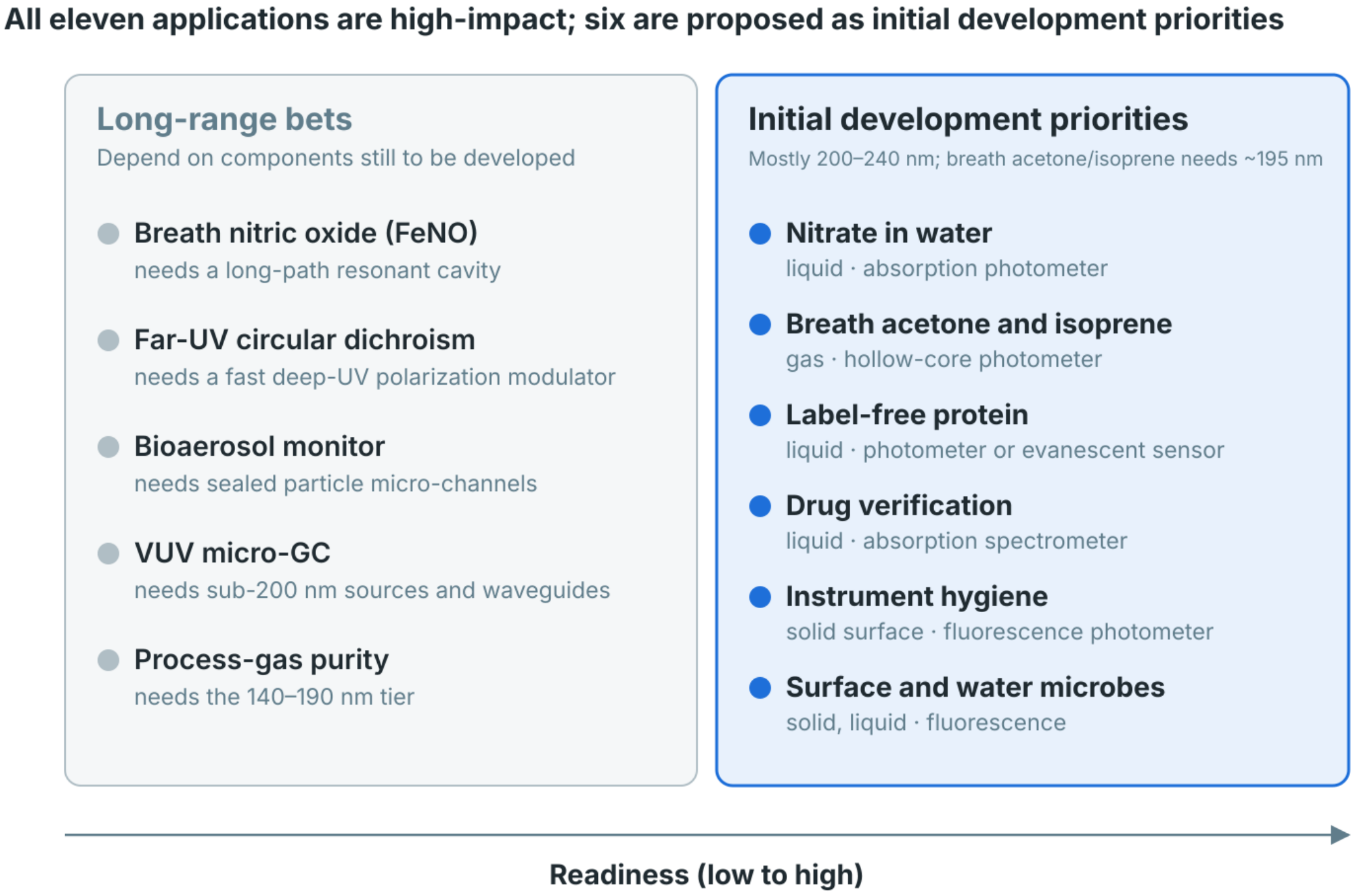

*Fig. 16. The eleven applications by readiness*

All eleven applications are high-impact; they differ in readiness. Readiness here means whether the chip can be built largely from existing AlN/AlGaN-on-sapphire parts at 200–240 nm (the breath acetone/isoprene sensor also needs a filtered microplasma source and short sub-200 nm optics near 195 nm), or depends on components still to be developed: sub-200 nm sources and waveguides (micro-GC, process-gas purity), long-path resonant cavities (breath nitric oxide), fast deep-UV polarization modulators (circular dichroism) or sealed particle micro-channels with single-particle detection (bioaerosol monitor). Positions within a column are not ranked.

TABLE IV. The eleven applications, their samples, chip architectures and wavelength bands

| Application | Sample | Chip architecture | Main band (nm) |
| --- | --- | --- | --- |
| Nitrate in water | Liquid | Absorption photometer | 217–240 |
| Breath acetone, isoprene, ammonia | Gas | Hollow-core multichannel absorption photometer; additional channels needed for independent mixture quantification | 190–217 |
| Breath nitric oxide | Gas | Hollow-core cell with resonant cavity | 225–230 |
| Drug verification | Liquid | Absorption spectrometer | 200–240 |
| Instrument hygiene | Solid surface | Fluorescence photometer | 224 ex / 340 em |
| VUV micro-GC | Gas | Hollow-core absorption spectrometer | 160–240; optional 121.6 |
| Process-gas purity | Gas | Absorption photometer | 140–190 |
| Label-free protein | Liquid | Absorption photometer or ATR | 190–214 |
| Far-UV circular dichroism | Liquid | Polarization-modulated photometer | 180–240 |
| Surface and water microbes | Solid, liquid | Fluorescence photometer or spectrometer | 224 ex / 300–500 em |
| Bioaerosol monitor | Gas with particles | Micro-channel fluorescence photometer (two bands plus scatter) | 224 ex / 300–500 em |

## VIII. PRACTICAL CHALLENGES AND SOLUTIONS

Each obstacle has a practical answer, and most answers reuse parts already in the chip.

TABLE V. PRACTICAL CHALLENGES AND PROPOSED SOLUTIONS

| Challenge | Effect on sensing | Proposed solution |
| --- | --- | --- |
| Water absorption below 190 nm | Saturates liquid measurements | Evanescent (ATR) sensing; micrometer channels |
| $O_2$ and $H_2O$ absorption in gas below 195 nm | Masks trace gases | Reference channel; dry $N_2$ purge of the optical path; work above 195 nm when possible |
| Short path lengths for trace gases | Weak signal at ppb levels | Hollow-core spiral waveguides; resonant cavities; lock-in detection |
| Overlapping spectra in mixtures | Poor selectivity | Full spectra with least-squares fitting; pre-separation on a micro-GC column |
| Stray excitation light in fluorescence | High background | 90° collection geometry; excitation-rejection filters; emission-band filters and suitable fluorescence detectors |
| Sample photodamage | Drift during measurement | Pulsed, low-dose excitation; flowing samples; measurement in milliseconds |
| Window fouling and biofilm | Slow signal loss | Out-of-band reference wavelength; UV self-cleaning; disposable cuvettes |
| Low output of deep-UV LEDs | Noise | Waveguide coupling instead of free space; averaging; photon-counting detectors |
| Patient and operator safety | UV exposure | Fully enclosed optical paths; interlocks; spectral filtering where needed; verification that any accessible UV exposure remains within applicable limits |

## IX. CONCLUSIONS

Deep-UV chips can turn the strongest molecular absorptions into small, reagent-free sensors for medicine, chemistry and biology. Of the eleven applications proposed, six are suggested as initial development priorities, although their component requirements differ: nitrate in water, breath acetone and isoprene, label-free protein, drug verification, instrument hygiene and surface microbes.

The other five depend on components still in development: sub-200 nm fluoride waveguides and microplasma sources, long-path resonant cavities, deep-UV polarization modulators and sealed particle micro-channels. They include some of the most valuable targets: breath nitric oxide, far-UV circular dichroism, bioaerosol monitoring, the VUV micro-gas-chromatograph and process-gas purity. Three building blocks serve nearly every application: a hollow-core long-path gas cell, an evanescent liquid sensor and a 90° fluorescence channel. Developing these first would give the fastest route from laboratory spectroscopy to deployed sensors.

Absorption bands quoted without a citation (ammonia, oxygen, water vapor, peptide bonds, nucleic acids) are standard spectroscopic values given approximately.